# Estimation of the Stress Concentration Factor and Stress Gradient around Weld Beads Using Machine Learning

Mao Yokoyama[1,*], Fei Wang[2], Tetsuo Okada[3], Yasumi Kawamura[3], Ginga Hayakawa[4]

[1] *Graduate School of Engineering Science, Yokohama National University*
e-mail: yokoyama-mao-sd@ynu.jp
[2] *Hitachi Zosen Corporation*
[3] *Professor, Faculty of Engineering, Yokohama National University*
[4] *Technical Staff, Faculty of Engineering Technology Section, Yokohama National University*

**Abstract**

In large-scale structures, such as ships, welds are likely to initiate fatigue cracks; therefore, the fatigue strength of welds needs to be estimated. This quantity is significantly affected by the stress concentration factor at the weld toe and the stress gradient in the plate thickness direction. Once the stress concentration factor and stress gradient are identified, the fatigue strength of the material can be estimated, for example, using a Siebel diagram. Therefore, the stress concentration factor and stress gradient need to be estimated accurately based on the dimensions and shapes of the weld and joined plates. In this paper, we introduced a machine learning approach as a surrogate model for the finite element method to estimate the stress concentration factor and stress gradient from various combinations of dimensions/shape parameters of a cruciform joint, that is, the main plate thickness, attached plate thickness, weld leg length, flank angle, and toe radius.

## 1. INTRODUCTION

In large structures, such as ships, welding beads are frequently the initiation points of fatigue cracks; thus, the fatigue strength of such welded parts needs to be estimated. This quantity is considerably influenced by the stress concentration factor (SCF) at the toe and the stress gradient (SG) in the plate thickness direction. Once the SCF and SG are identified, the fatigue strength can be calculated, for example, using a Siebel diagram [1]. The SCF and SG depend on weld shape parameters, such as the weld toe radius and flank angle. Therefore, the SCF and SG need to be estimated accurately from the weld shape parameters to estimate the fatigue strength accurately.

For many years, attempts have been made to estimate the stress concentration from shape parameters. Nishida [2] reported a formula for the SCF of strips with fillets on both sides using photoelastic experiments. To apply Nishida’s formula to welding beads, Ushirokawa et al. [3] adjusted the coefficients using the finite element method (FEM), and Tsuji [4] used the boundary element method instead. Okada et al. [5] applied a regression analysis to establish formulae for the SCF and SG using several FEM results. All these studies derived approximate formulae that are easy to calculate and are accurate within the targeted range of parameters. However, the accuracy of these models has not yet been validated for parameters outside the assumed range.

In recent years, several studies have been conducted on machine learning. A surrogate model for numerical simulations is a successful application of machine learning in engineering. For example, Ichinose et al. [6] estimated the wake distribution from hull offset data, Lee et al. [7] estimated the wake distribution from the stern fin position and attack angle, and Kim et al. [8] estimated the propulsion performance from the hull form. All these studies used machine learning to create a surrogate model for the computational fluid dynamics calculations. In this context, we applied machine learning to establish a surrogate model to calculate the SCF and SG from various combinations of dimensions/shape parameters of a non-load-carrying cruciform fillet welded joint under axial and bending loads to resolve the aforementioned problems in past estimation formulae. First, we prepared FEM models for 100,000 sets of random parameter combinations, maintaining an equivalent mesh quality, particularly at the weld toe. Then, we obtained the SCFs and SGs for the 100,000 sets of parameter combinations using FEM. Finally, we trained and tested the neural network using the obtained sets of dimensions/shape parameters and discussed the advantages of the surrogate model over past estimation formulae.

# 2. ESTIMATION OF STRESS CONCENTRATION FACTOR AND STRESS GRADIENT USING FEM

## *2.1 FEM analysis model*

This section reports the SCF and SG of cruciform joints subjected to axial and bending forces. Both the SCF and SG were calculated through FEM using the following parameters: main plate thickness ($t$), attached plate thickness ($t_p$), weld leg length ($h_p$), toe radius ($\rho$), and flank angle ($\theta$), as shown in Fig. 1.

Taking advantage of the vertical and horizontal symmetries of the cruciform joint, a 1/4 model was used for the FEM analysis as shown in Fig. 2 and 3. Plane stress elements were applied with the plate thickness of 1mm, a Young's modulus of 206,000 MPa, and a Poisson's ratio of 0.3.

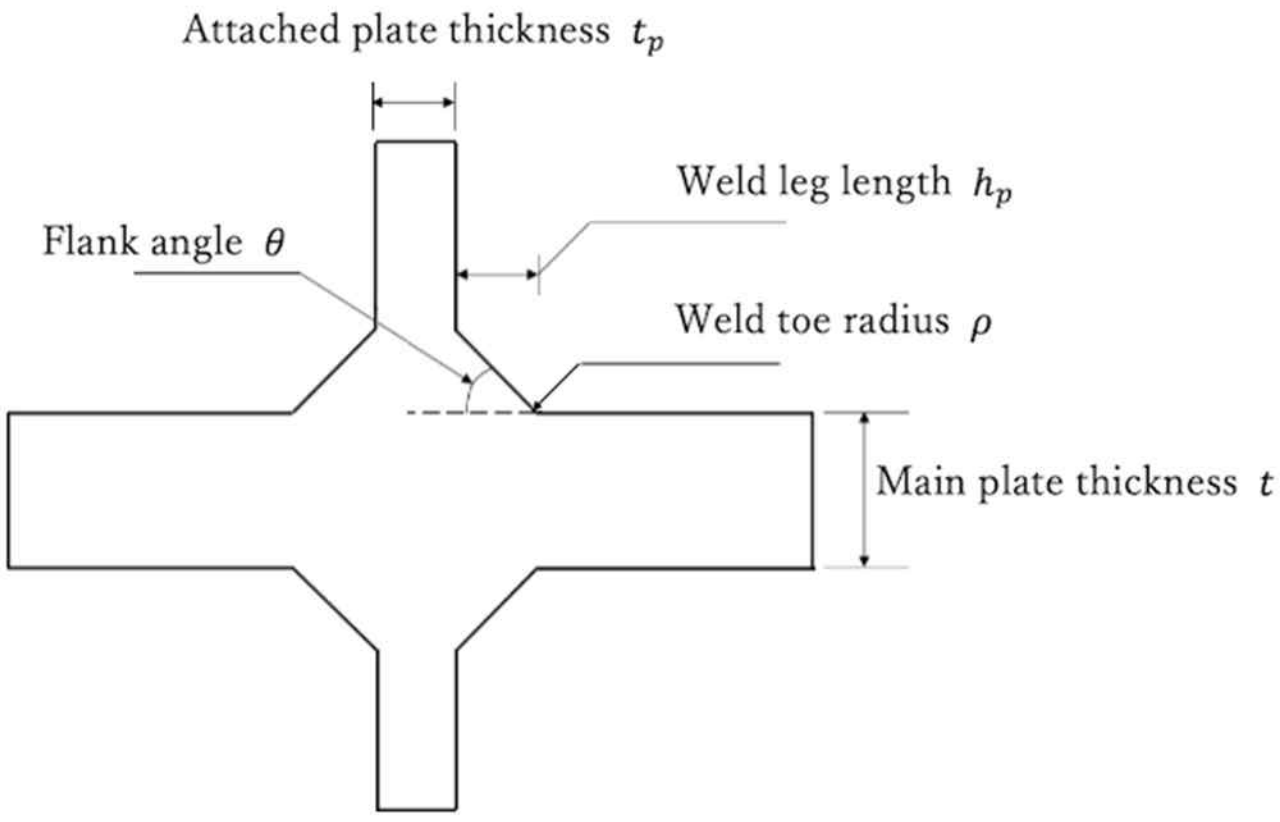

***Fig. 1*** *Cruciform joint model*

To apply a nominal stress of $\sigma_0 = 1$ MPa, a uniformly distributed load of 1 N/mm was applied to the ends in the axial force case as shown in Fig. 2, and a linearly varying load of 0−1 N/mm was applied in the bending case, as shown in Fig. 3. Symmetrical boundary conditions were applied to edges AB and BC for the axial load case, whereas for the bending case, edges AB was symmetrically supported and the edge BC was antisymmetrically supported.

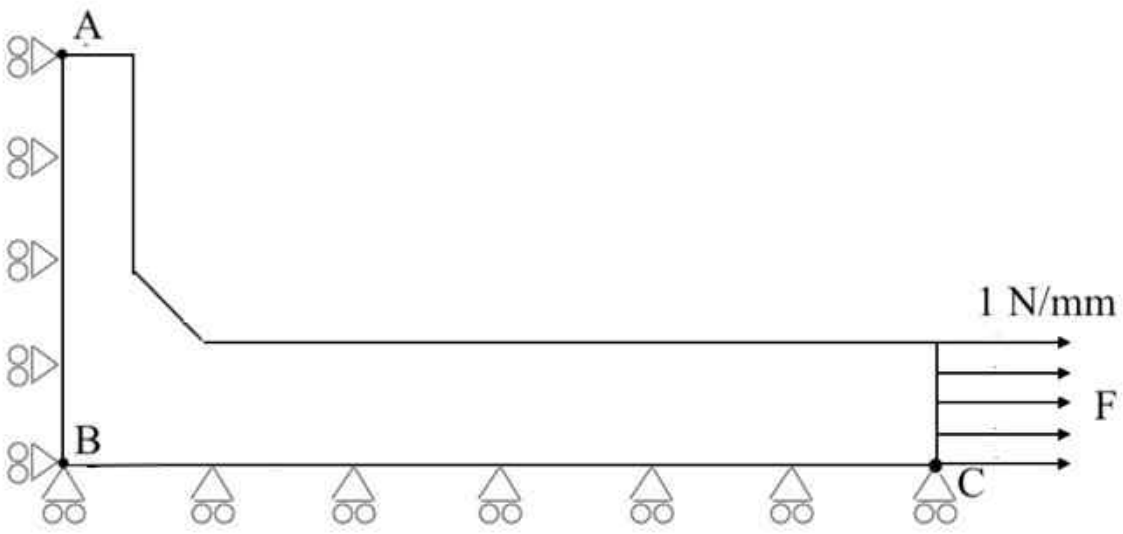

***Fig. 2*** *Model subjected to axial force*

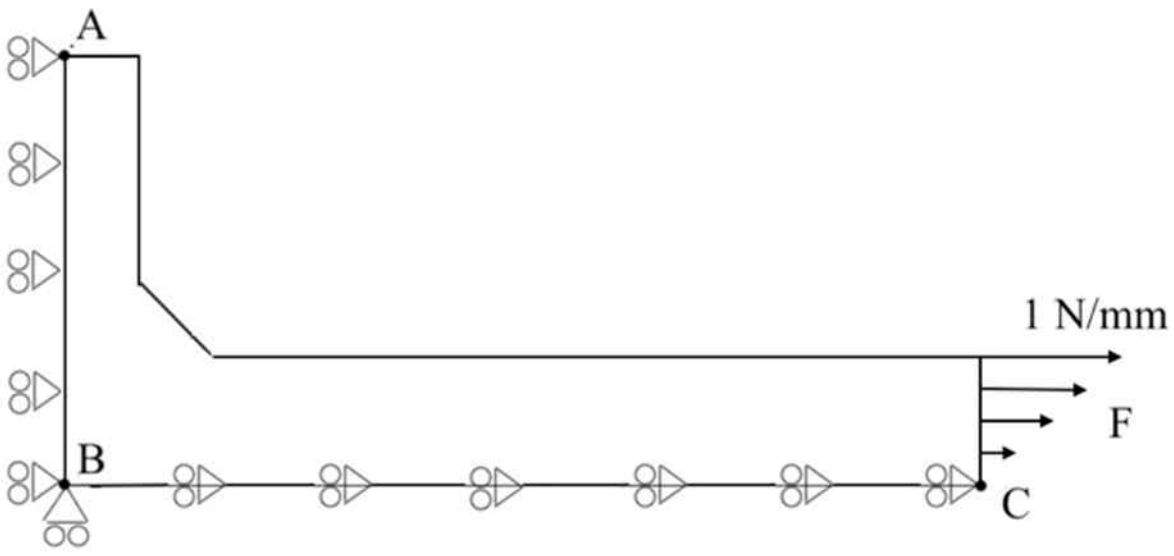

***Fig. 3*** *Model subjected to bending*

## *2.2 Generation of FEM model with varying parameters*

Table 1 lists the ranges of each parameter. Random numbers were generated under a uniform distribution within each parametric range to create 100,000 sets of data. The length of the main plate ($\overline{BC}$ in Fig. 2 and 3) was fixed at 500 mm, and the height of the attached plate ($\overline{AB} - t/2$) was fixed at 60 mm.

***Table 1.*** *Range of each parameter*

| | $t$[mm] | $t_p$[mm] | $h_p$[mm] | $\rho$[mm] | $\theta$[°] |
|---|---|---|---|---|---|
| Present study | 10–120 | 10–90 | 4–13 | 0.3–3.0 | 30–60 |

A base model was created using the representative values for each parameter. The model was divided into 15 quadrilateral units, and each unit was divided into meshes so that an appropriate FEM analysis could be performed, as shown in Fig. 4. A uniform radial mesh with a side length of 0.05 mm was used as the weld toe. The shape of each unit changed according to the change in the parameters, and the internal mesh was changed automatically using bilinear interpolation to fit the new shape of the unit. However, a 0.05mm mesh size should be maintained at the weld toe to maintain the FEM quality. Therefore, for Units 13, 14, and 15, it was necessary to increase or decrease the number of meshes, and the arc portion was equally divided such that the element size was as close as possible to 0.05 mm. Fig. 5 shows an example of increasing the number of mesh divisions, and Fig. 6 shows an example of decreasing it.

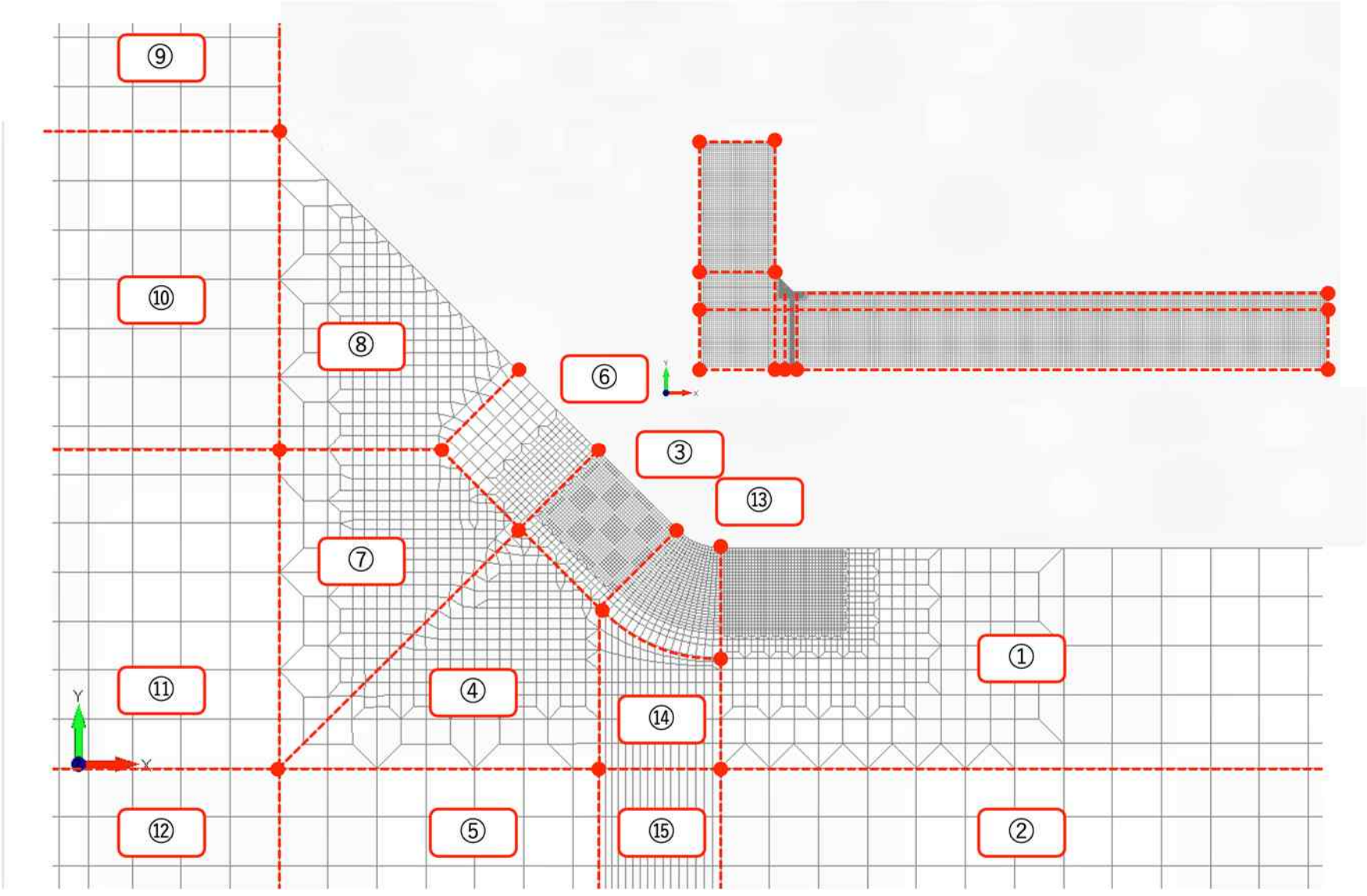

***Fig. 4*** *Base model divided to 15 units*

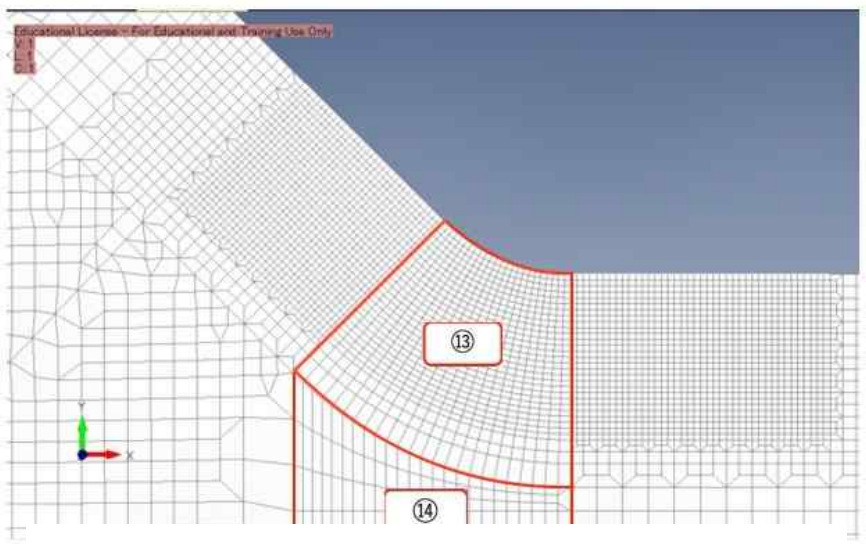

***Fig. 5*** *Example of increasing the number of mesh divisions*

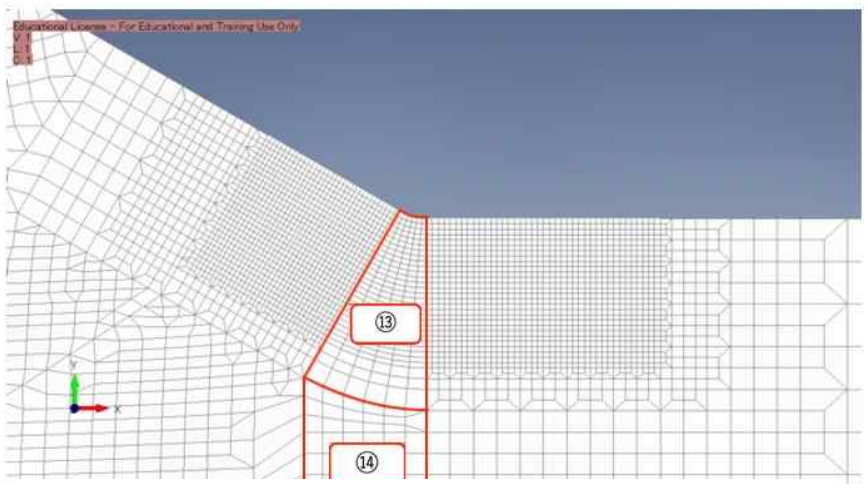

***Fig. 6*** *Example of decreasing the number of mesh divisions*

To generate FEM meshes for each of the 100,000 sets of data, we developed a program that performs the above calculations according to the changes in the parameters and automatically divides them into appropriate meshes. NX Nastran was used for the analysis solver.

## ***2.3 Calculation of stress concentration factors and stress gradients***

The SCF and SG are expressed, respectively, as follows:

$$\text{SCF} = \frac{\sigma_{max}}{\sigma_0} \quad (1),$$

$$\text{SG} = \frac{\sigma_{max} - \sigma_1}{\sigma_0} \quad (2)$$

where $\sigma_{max}$ is the maximum stress on the weld toe surface; $\sigma_0$ is the nominal stress; and $\sigma_1$ is the normal stress parallel to the surface at a depth of 1 mm from the position where the maximum stress $\sigma_{max}$ occurs.

We calculated the SCF and SG for the 100,000 datasets. The Pearson correlation coefficient was obtained for the 100,000 sets of data to investigate the effect of each parameter on the SCF and SG. Fig. 7 and 8 show the Pearson correlation coefficient diagrams for the axial force and bending cases, respectively.

| | $t$ | $t_p$ | $h_p$ | $\rho$ | $\theta$ | SCF | SG |
|---|---|---|---|---|---|---|---|
| $t$ | 1.00 | 0.00 | 0.00 | 0.00 | 0.00 | 0.28 | 0.17 |
| $t_p$ | 0.00 | 1.00 | 0.00 | 0.00 | 0.00 | 0.36 | 0.22 |
| $h_p$ | 0.00 | 0.00 | 1.00 | 0.00 | 0.00 | 0.07 | 0.05 |
| $\rho$ | 0.00 | 0.00 | 0.00 | 1.00 | 0.00 | -0.74 | -0.84 |
| $\theta$ | 0.00 | 0.00 | 0.00 | 0.00 | 1.00 | 0.23 | 0.21 |
| SCF | 0.28 | 0.36 | 0.07 | -0.74 | 0.23 | 1.00 | 0.97 |
| SG | 0.17 | 0.22 | 0.05 | -0.84 | 0.21 | 0.97 | 1.00 |

***Fig. 7*** *Correlation coefficient for the axial force* case

| | $t$ | $t_p$ | $h_p$ | $\rho$ | $\theta$ | SCF | SG |
|---|---|---|---|---|---|---|---|
| $t$ | 1.00 | 0.00 | 0.00 | 0.00 | 0.00 | 0.52 | 0.29 |
| $t_p$ | 0.00 | 1.00 | 0.00 | 0.00 | 0.00 | 0.18 | 0.11 |
| $h_p$ | 0.00 | 0.00 | 1.00 | 0.00 | 0.00 | 0.03 | 0.02 |
| $\rho$ | 0.00 | 0.00 | 0.00 | 1.00 | 0.00 | -0.70 | -0.83 |
| $\theta$ | 0.00 | 0.00 | 0.00 | 0.00 | 1.00 | 0.21 | 0.21 |
| SCF | 0.52 | 0.18 | 0.03 | -0.70 | 0.21 | 1.00 | 0.96 |
| SG | 0.29 | 0.11 | 0.02 | -0.83 | 0.21 | 0.96 | 1.00 |

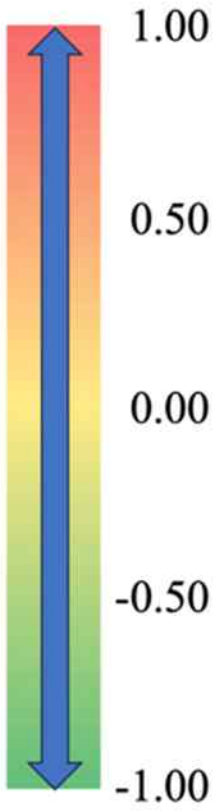

***Fig. 8*** *Correlation coefficient for the bending case*

From these figures, we observe that the correlation coefficients between the different parameters are all zero because the data are generated randomly under a uniform distribution. The SCF and SG showed a strong positive correlation. Regarding the correlation between each parameter and the FEM results, the toe radius exhibited the largest negative correlation in both the axial force and bending cases. The SCF increased as the main plate thickness increased; however, this was more pronounced in the case of bending. For the axial force, the attached plate thickness had a larger positive correlation than the main plate thickness. In the case of bending, the attached plate thickness had a correlation of less than half the main plate thickness and a smaller value than the flank angle. The weld leg length had very little effect in either the axial force or bending cases.

## 3. DEVELOPMENT OF THE FEM SURROGATE MODEL USING MACHINE LEARNING

### *3.1 Machine learning model*

The machine learning model underwent some optimizations, and its configuration is shown in Table 2. The 100,000 data points were normalized and divided into training, test, and validation sets of 64 %, 20 %, and 16 %, respectively.

***Table 2.*** *Machine learning model*

| | |
|---|---|
| Learning rate | 0.001 |
| Input layer units | $5(t, t_p, h_p, \rho, \theta)$ |
| Hidden layers | 3 |
| Hidden layer units | 128 |
| Output layer units | 2(SCF,SG) |
| Epochs | 200 |
| Batch_size | 32 |
| Optimizer | SGD |
| Loss | MSE |
| Metrics | RMSE |
| Accuracy | $R^2$ _score |
| Activation function | ReLU |

### *3.2 Comparison of machine learning model and FEM results*

For the 100,000 data points, Fig. 9 shows the SCF for the axial force case, Fig. 10 shows the SG for the axial force case, Fig. 11 shows the SCF for the bending case, and Fig. 12 shows the SG for the bending case.

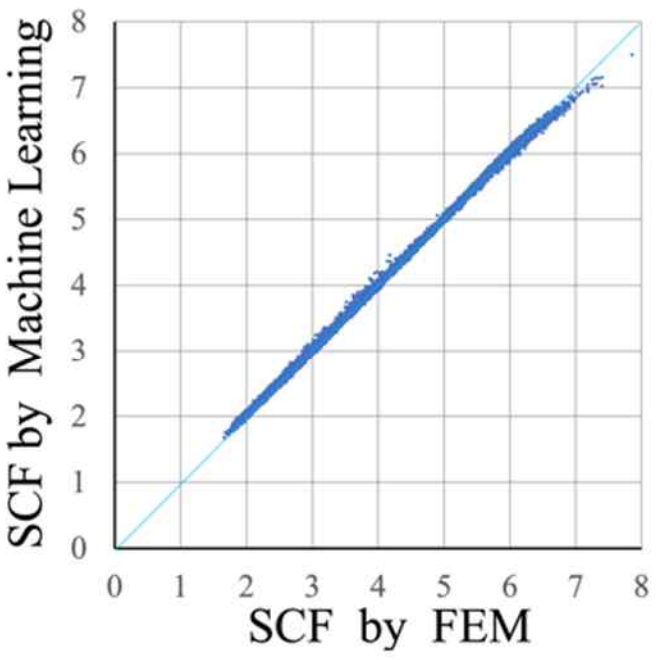

***Fig. 9*** *SCF by machine learning (axial force case)*

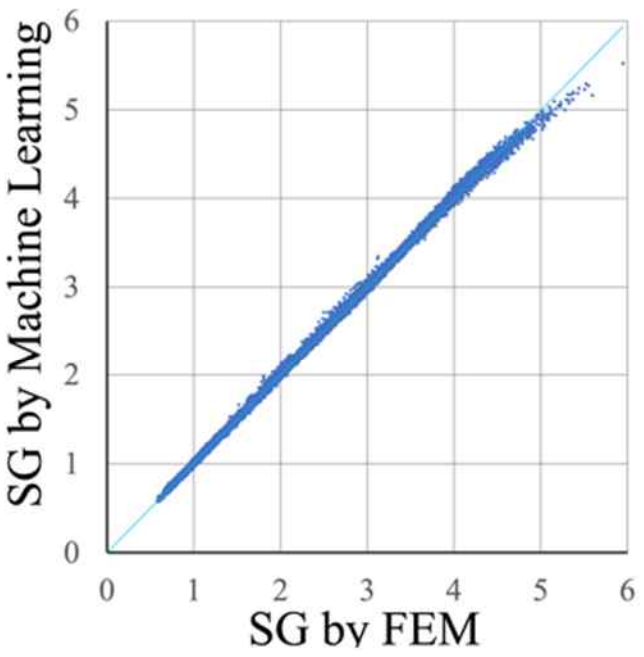

***Fig. 10*** *SG by machine learning (axial force case)*

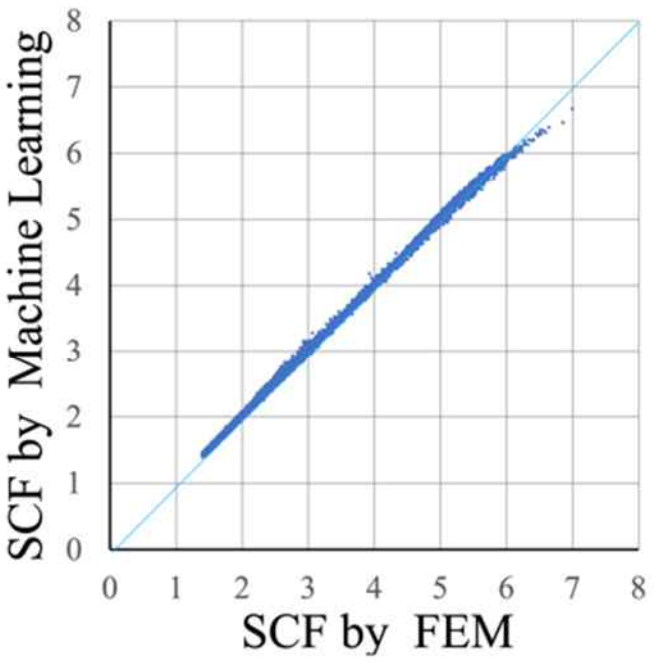

***Fig. 11*** *SCF by machine learning (bending case)*

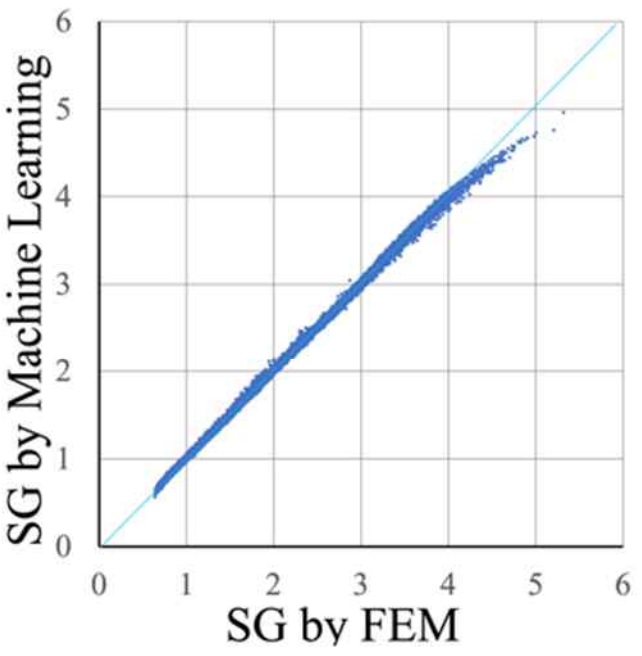

***Fig. 12*** *SG by machine learning (bending case)*

Both the SCF and SG agreed very well, but small deviations were observed when the SCF and SG were large. The largest SCF and SG value were observed for $t = 120$ mm (max), $t_p = 90$ mm (max), $h_p = 13$ mm (max), $\rho = 0.3$ mm (min), and $\theta = 60°$ (max).

## 4. COMPARISON WITH PAST FORMULAE

### ***4.1 Comparison of stress concentration factor***

Fig. 13, 14, and 15 show a comparison of the SCFs of the axial force case between the studies by Ushirokawa [3], Tsuji [4], and Okada [5], and this study, respectively. For Ushirokawa’s and Tsuji’s formulae (Fig. 13 and 14), all the results for the 100,000 data points were plotted. Okada’s formula had some limitations in the range of parameters, that is, the flank angle was fixed at 45° and the formula did not work for very small values of $t$ and $h_p$. Therefore, for the comparison with Okada’s formula, we generated 1,000 data points following the uniform distribution within the range of the "evaluation data" in Table 3. Ushirokawa’s formula tended to overestimate the SCF, and the deviation was large. Tsuji’s formula tended to underestimate when the SCF was large. Okada’s formula tended to underestimate the overall value, but the divergence was small. Overall, the agreement of the machine learning results was excellent compared with the other 3 formulae.

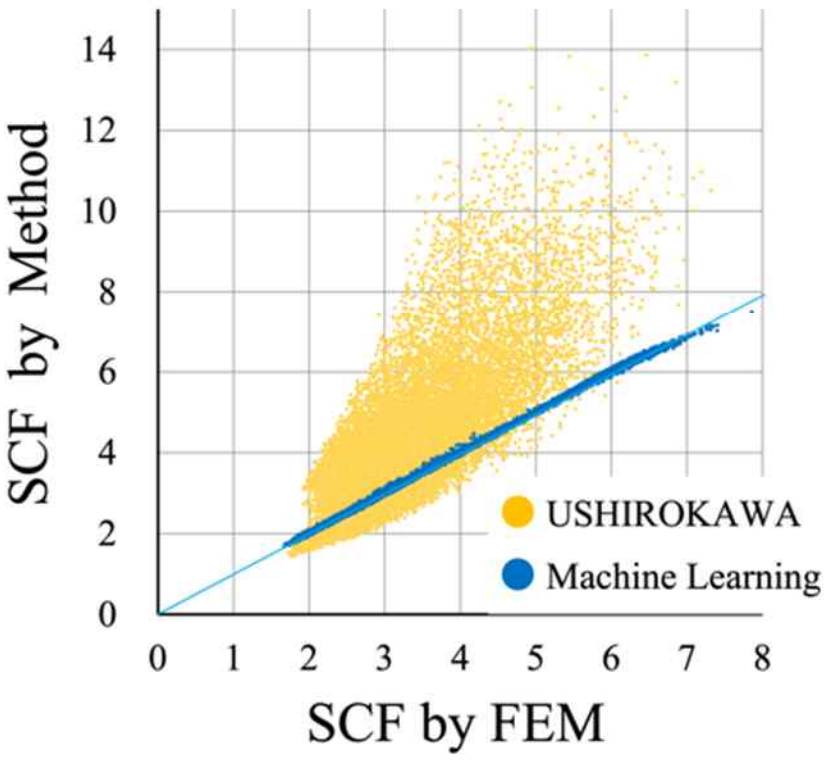

***Fig. 13*** *Comparison of SCF by Ushirokawa and machine learning (axial force case)*

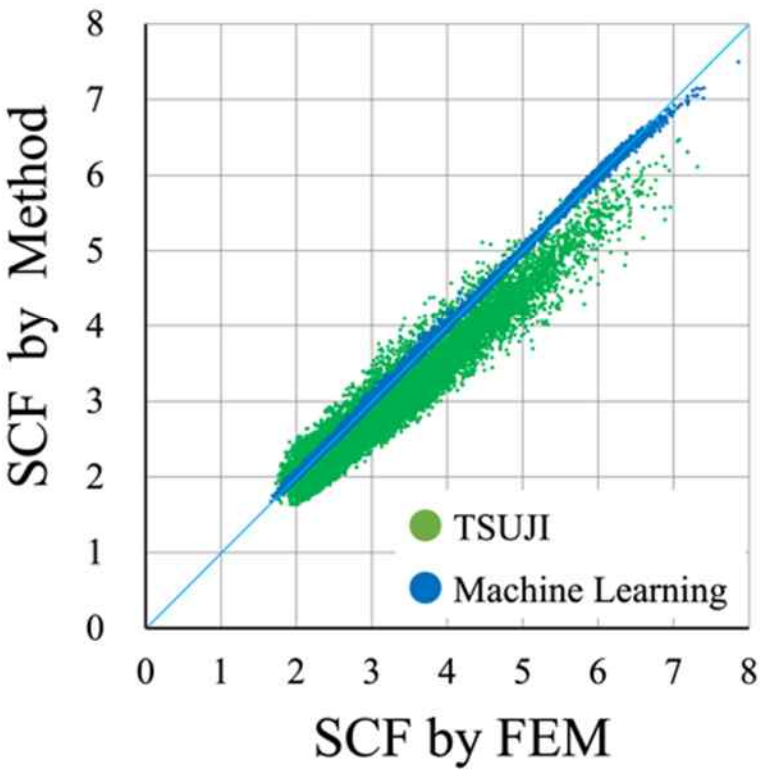

***Fig. 14*** *Comparison of SCF by Tsuji and machine learning (axial force case)*

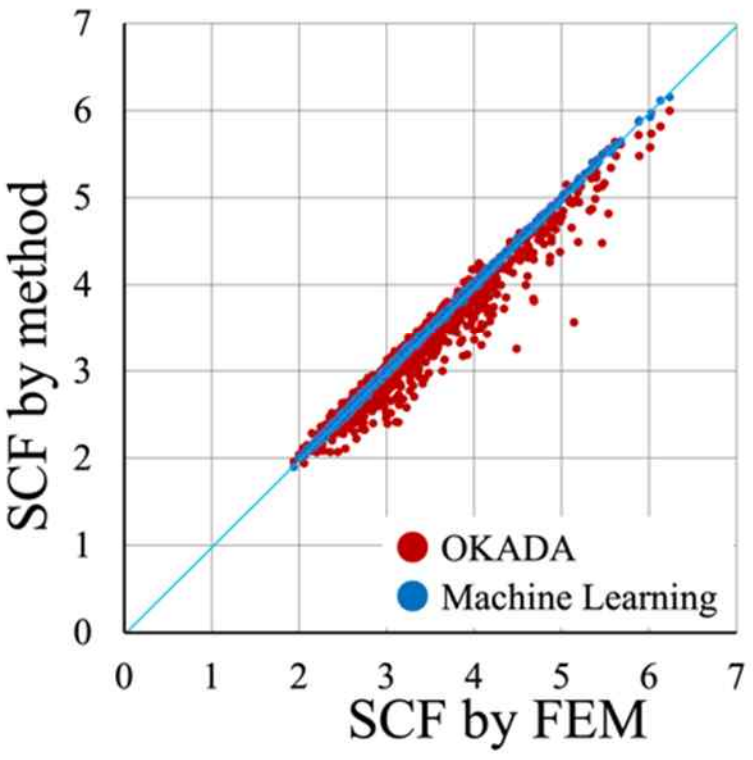

***Fig. 15*** *Comparison of SCF by Okada and machine learning (axial force case)*

***Table 3.*** *Range of each parameter for Okada’s formulae*

| | $t$[mm] | $t_p$[mm] | $h_p$[mm] | $\rho$[mm] | $\theta$[°] |
| --- | --- | --- | --- | --- | --- |
| Present study | 10–120 | 10–90 | 4–13 | 0.3–3.0 | 30–60 |
| Evaluation data | 12–120 | 10–90 | 5–13 | 0.3-3.0 | 45 |

Fig. 16, 17, and 18 show a comparison of the SCFs of the bending case between the studies by Ushirokawa, Tsuji, and Okada, and this study, respectively. The same 100,000 and 1,000 data points as in the axial force case were used here. There was divergence in the overall formula of Ushirokawa, but the divergence was relatively small when the SCF was small or large. Tsuji’s formula tended to underestimate the overall value, and the divergence was large. Okada’s formula showed a small deviation, but tended to underestimate. In this case, the agreement of the machine learning results was excellent compared with the other formulae.

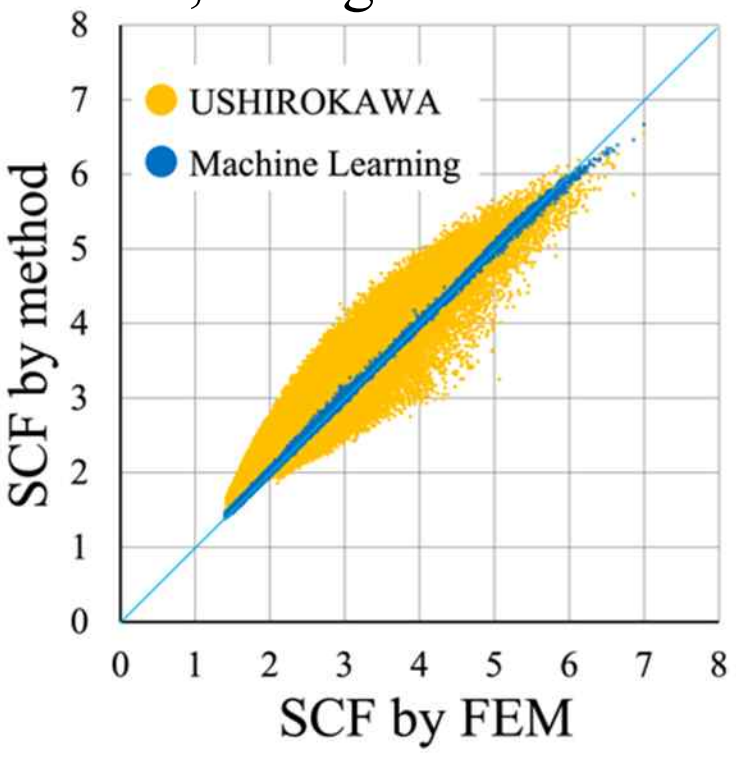

***Fig. 16*** *Comparison of SCF by Ushirokawa and machine learning (bending case)*

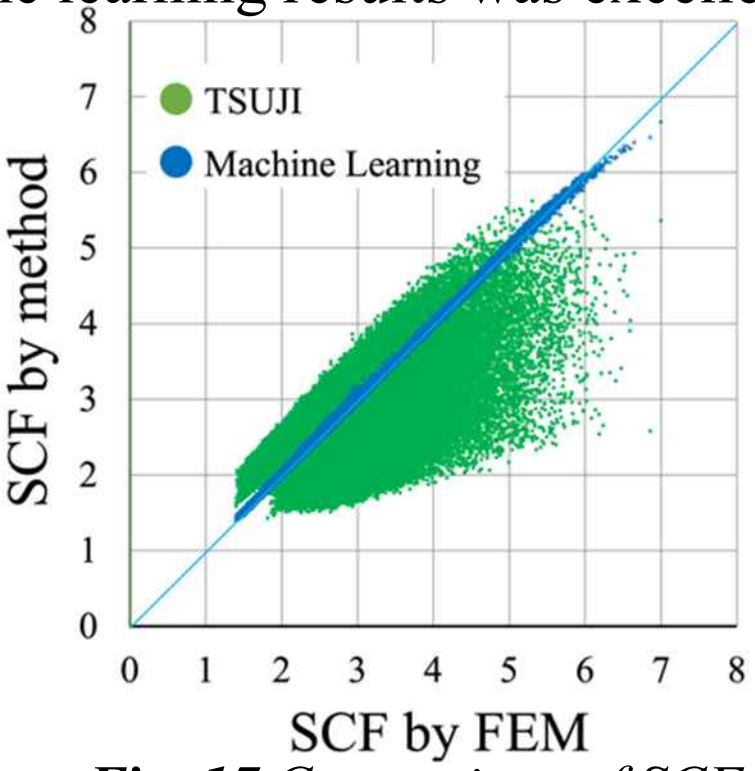

***Fig. 17*** *Comparison of SCF by Tsuji and machine learning (bending case)*

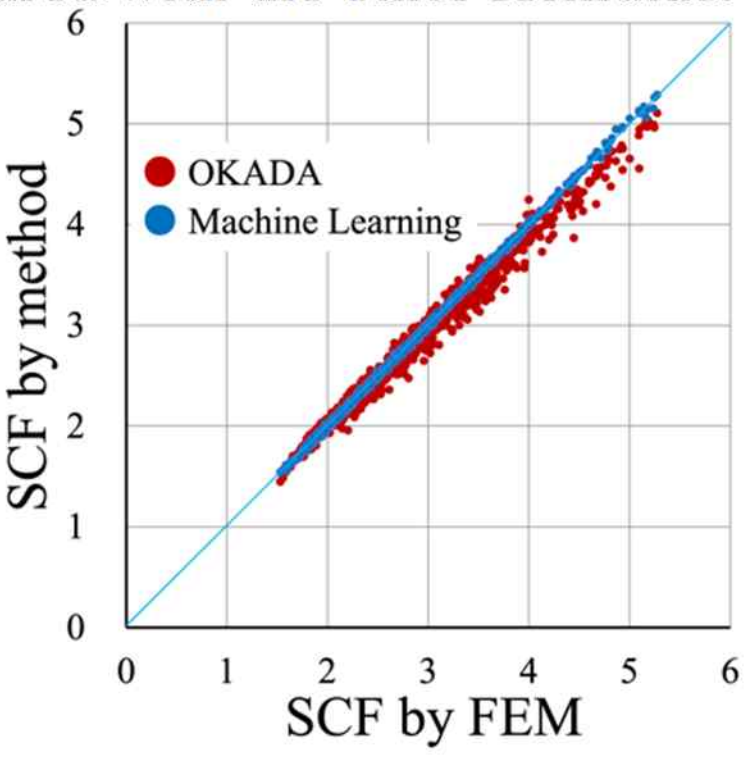

***Fig. 18*** *Comparison of SCF by Okada and machine learning (bending case)*

Subsequently, we examined the case in which only the toe radius and main plate thickness, which showed large Pearson correlation coefficients with the SCF and SG, were changed, and the other variables were maintained constant. First, we considered the case where only the toe radius was changed from 0.3 mm to 3 mm in increments of 0.1 mm with $t = 22$ mm, $t_p = 12$ mm, $h_p = 6.4$ mm, and $\theta = 45°$. Fig. 19 shows the SCF for the axial force case, and Fig. 20 shows the SCF for the bending case when the toe radius was changed.

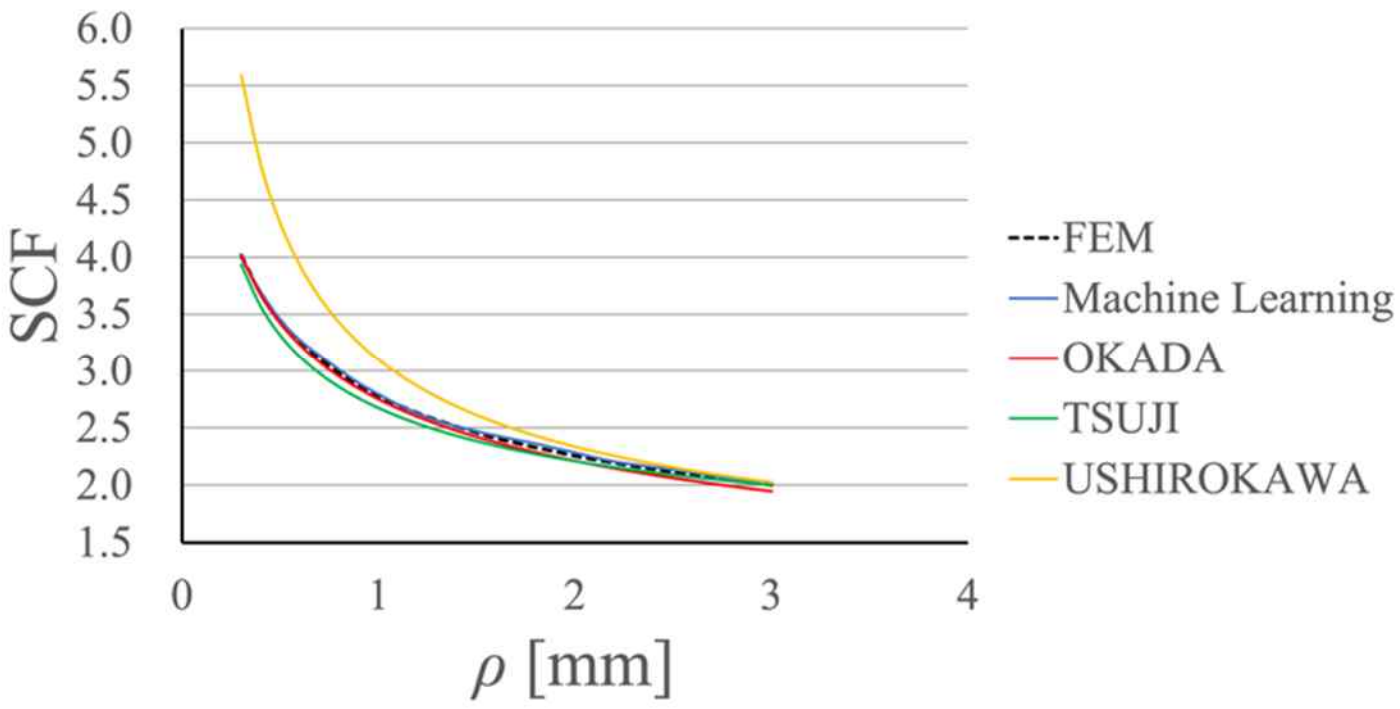

***Fig. 19** Comparison of SCF by changing $\rho$ (axial force)*

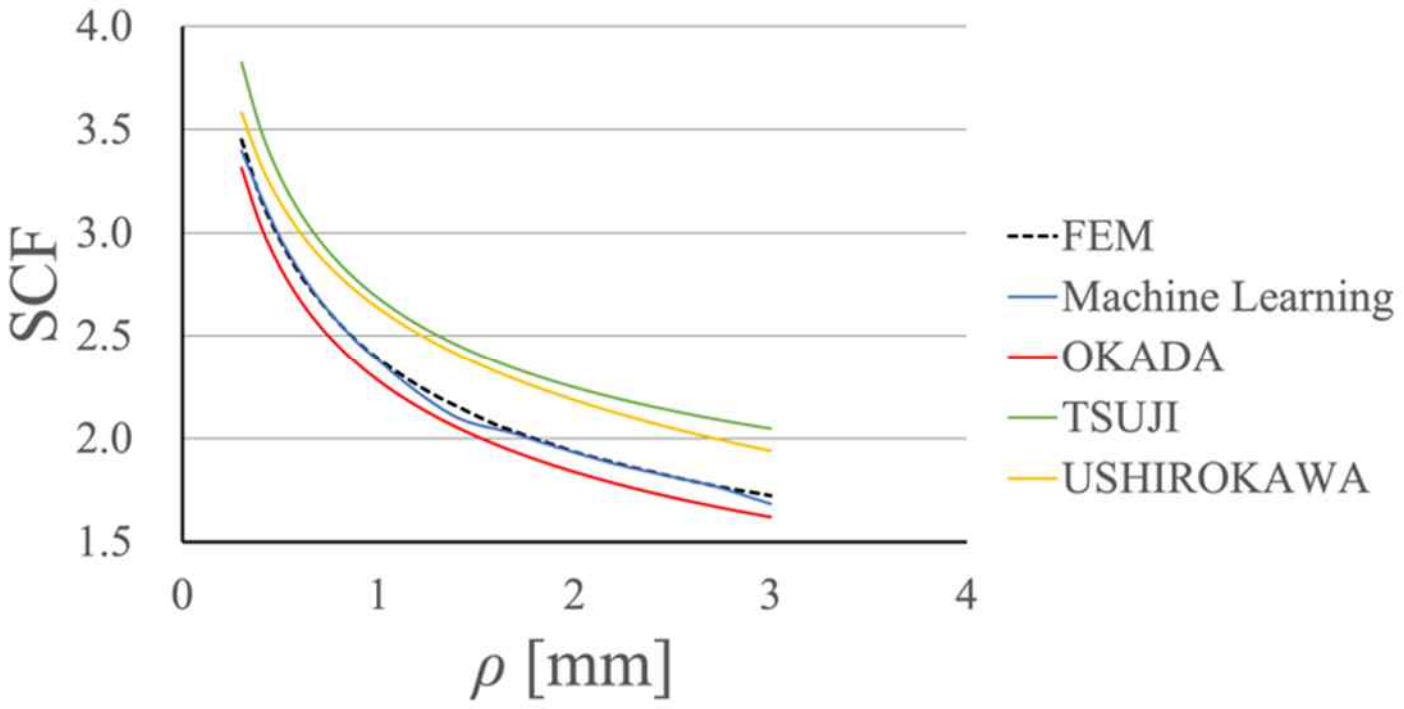

***Fig. 20** Comparison of SCF by changing $\rho$ (bending)*

The results of machine learning were consistent with those of the FEM, although they were not smooth, with small fluctuations. The second best formula was Okada's formula. Tsuji's formula showed a small error in the axial force case but an overestimation and a large error in the bending case. Ushirokawa's formula overestimated the SCF in both the axial force and bending cases, and the error was large.

Second, we considered the case where only the main plate thickness was changed from 12 mm to 120 mm in increments of 4 mm with $t_p = 60$ mm, $h_p = 6.4$ mm, $\theta = 45°$, and $\rho = 1.0$ mm. Fig. 21 shows the SCF for the axial force case, and Fig. 22 shows the SCF for the bending case when the main plate thickness was changed.

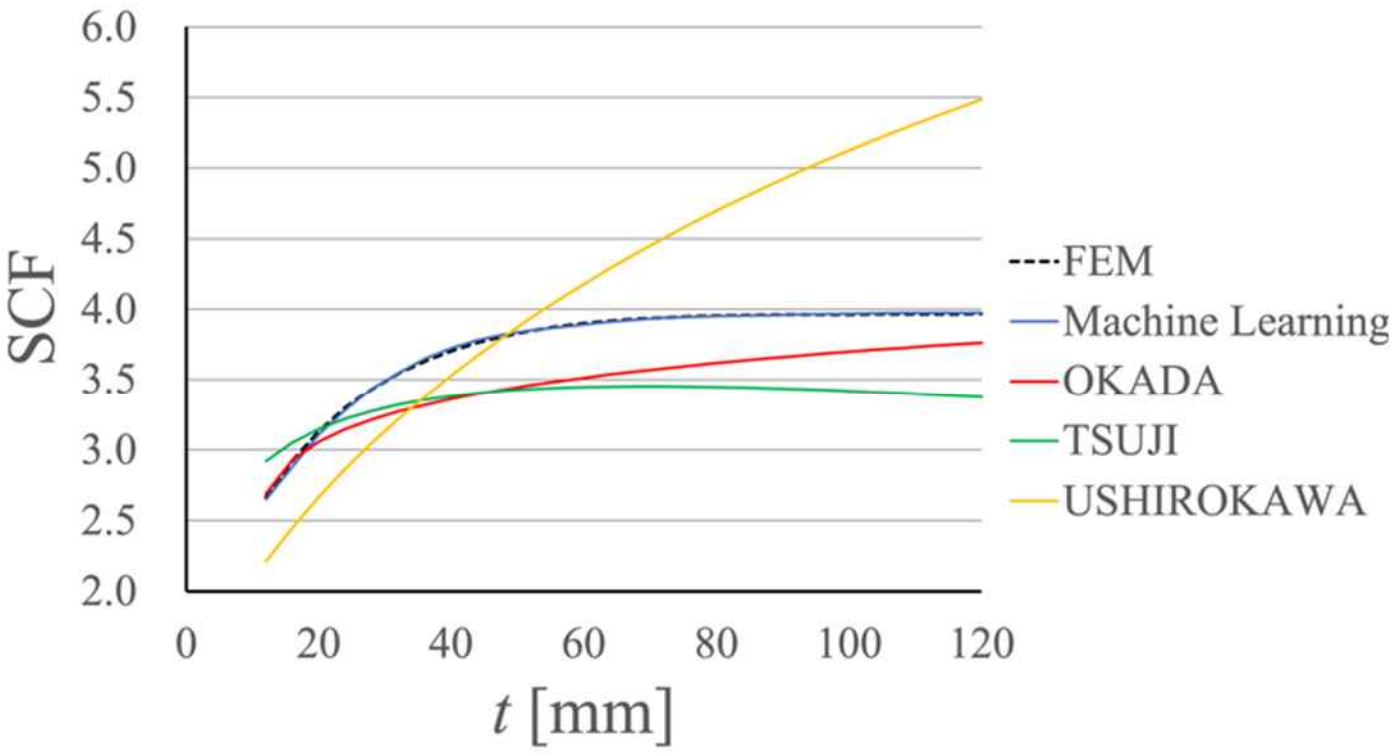

***Fig. 21** Comparison of SCF by changing $t$ (axial force)*

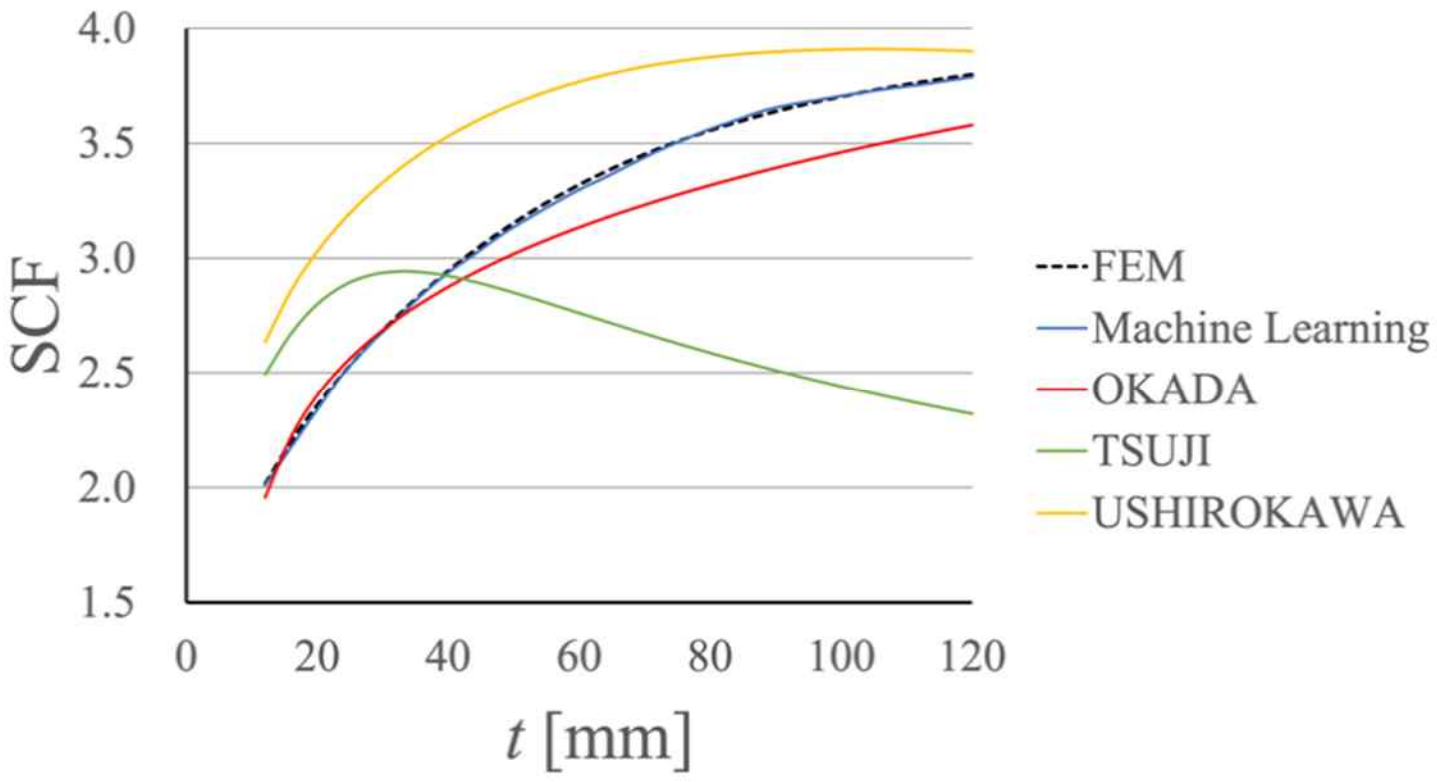

***Fig. 22** Comparison of SCF by changing $t$ (bending)*

The results of machine learning were consistent with those of the FEM. Okada's formula was the next best, but tended to underestimate slightly. The other formulae exhibited large errors. In the axial force case, Ushirokawa's formula underestimated when $t$ was small and overestimated when $t$ was large. However, Tsuji's formula tended to underestimate. In the bending case, Ushirokawa's formula always overestimated, and Tsuji's formula showed a large divergence.

### *4.2 Comparison of stress gradient*

The SG obtained using Okada's formula was compared with the machine learning results. Fig. 23 and 24 show a comparison of the SGs in the axial force and bending cases, respectively. The results of the present study were consistent with the FEM results. However, Okada's formula slightly overestimated the SG.

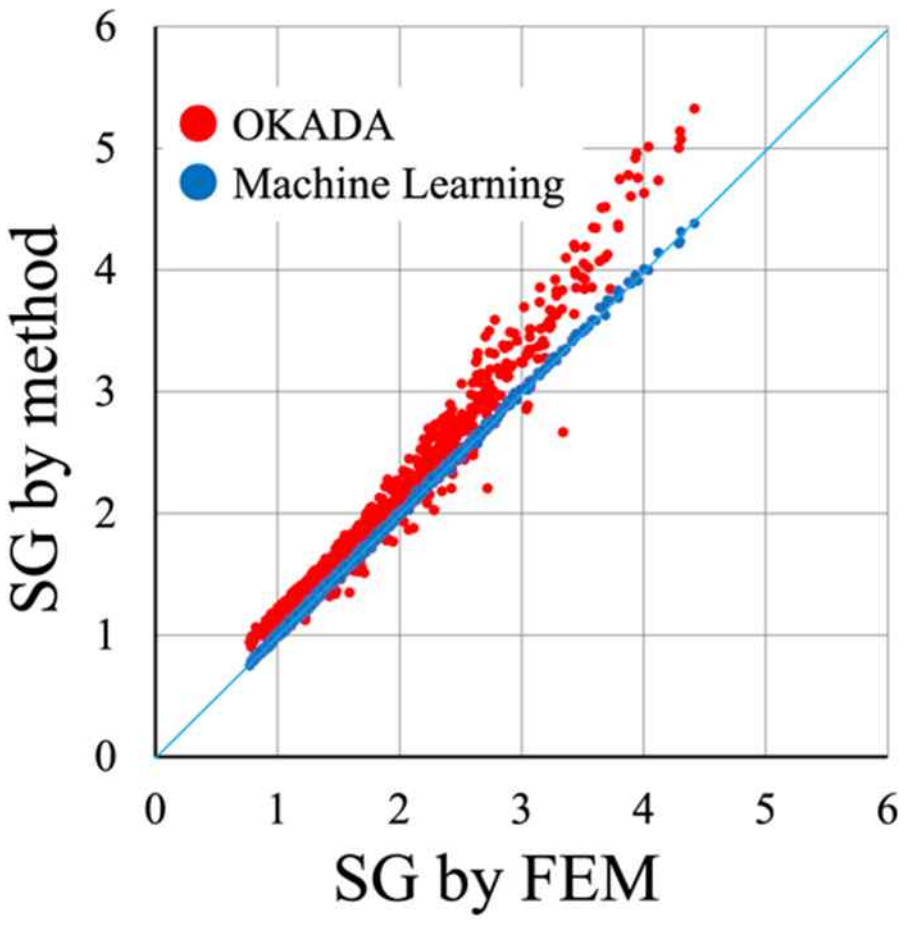

***Fig. 23*** *SG (axial force case)*

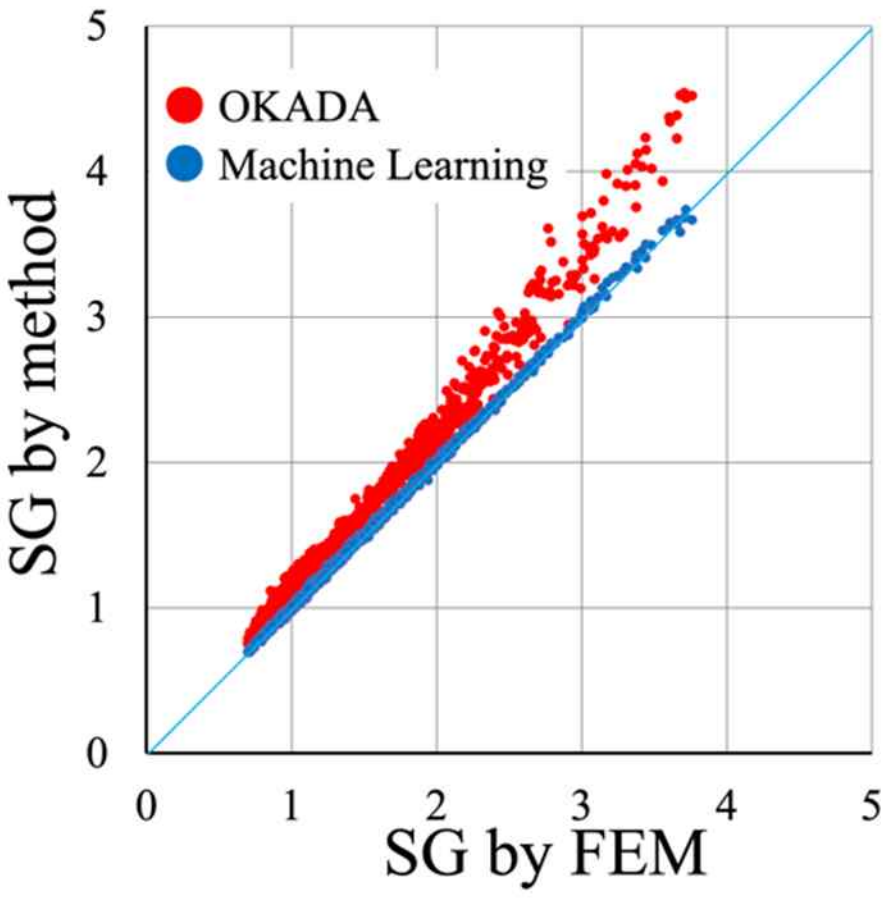

***Fig. 24*** *SG (bending case)*

Fig. 25 and Fig. 26 shows the comparisons of SGs when the toe radius was changed. The results of the present study were consistent with the FEM results. Okada’s formula slightly overestimated the SG.

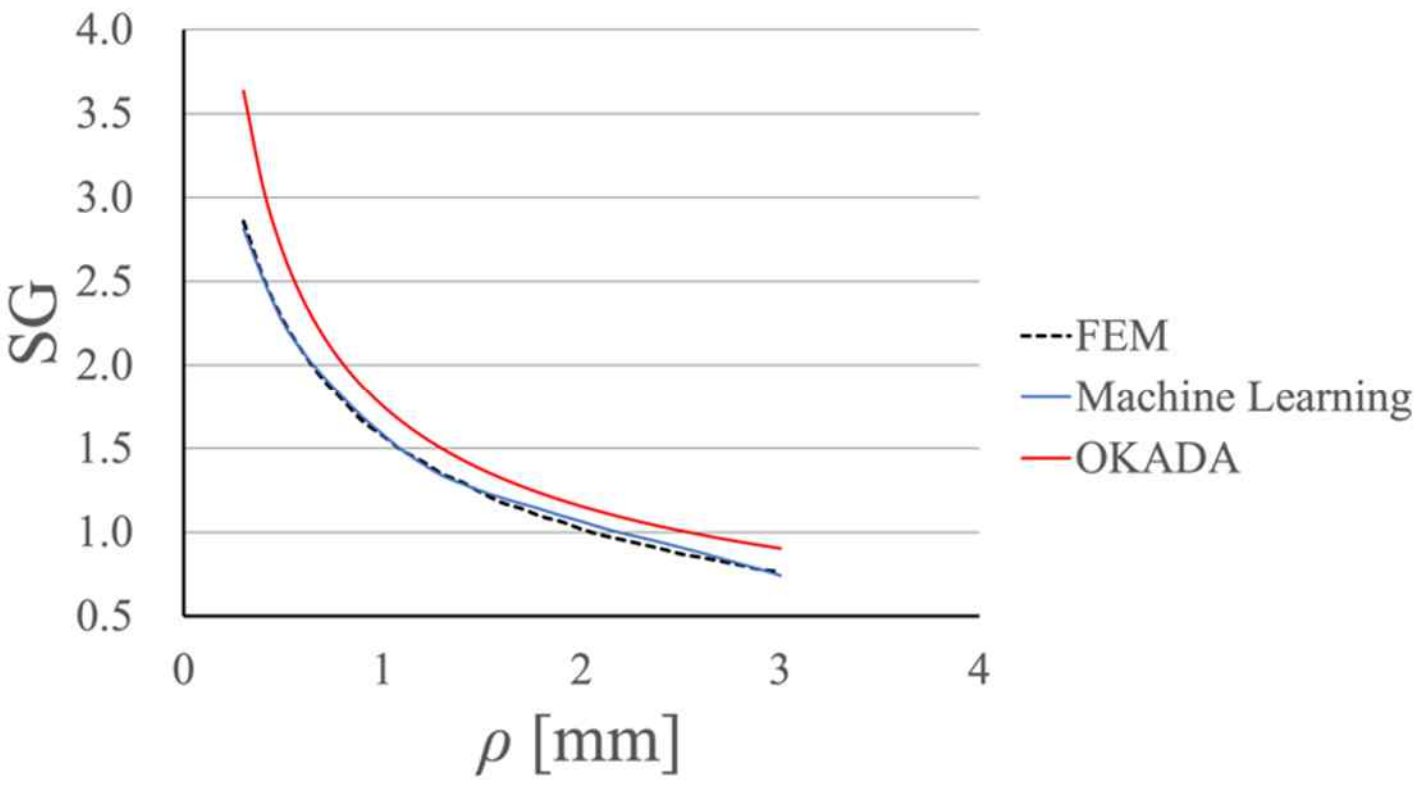

***Fig. 25*** *Comparison of SG by changing $\rho$ (axial force)*

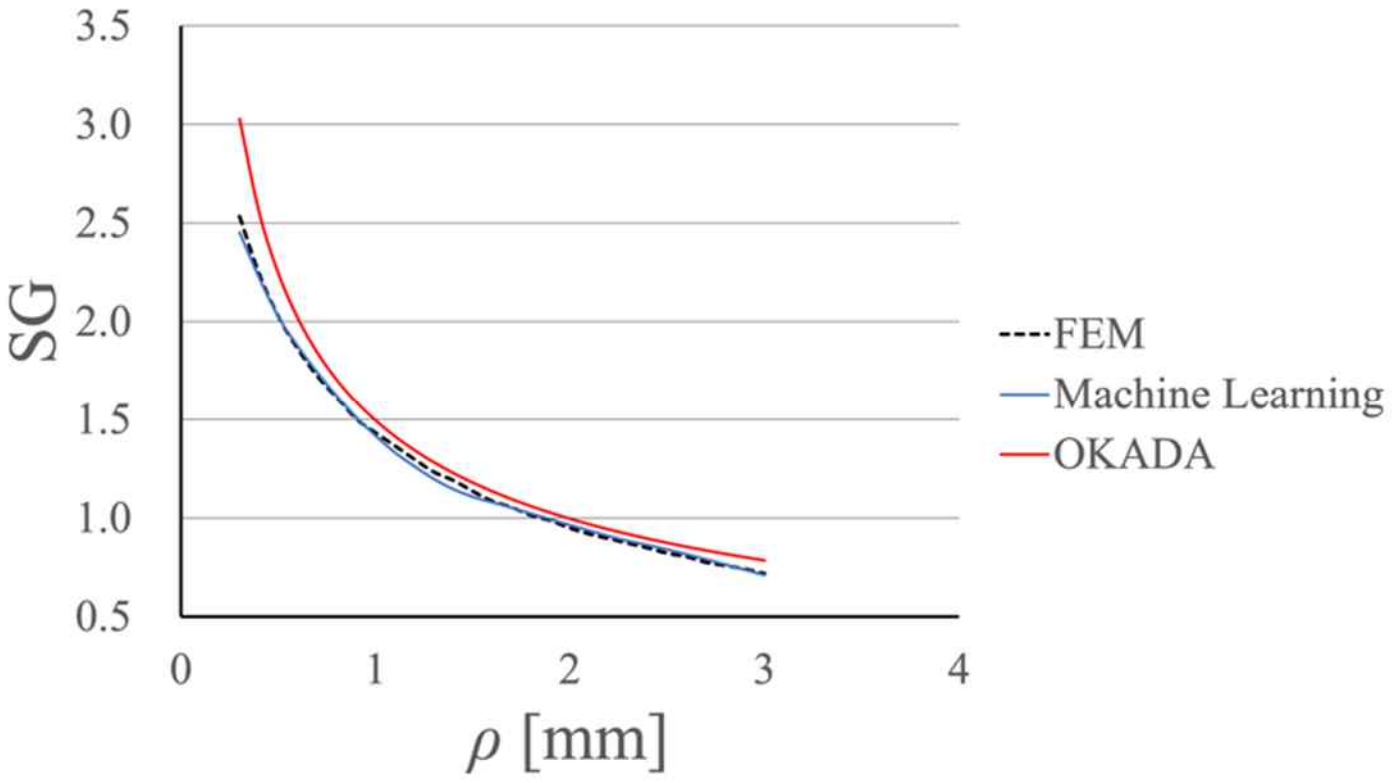

***Fig. 26*** *Comparison of SG by changing $\rho$ (bending)*

Fig. 27 and 28 shows the comparisons of the SGs when the main plate thickness was changed. The machine learning results were consistent with the FEM results. Okada’s formula tended to overestimate the SG in the bending case. In the case of the axial force, Okada’s formula overestimated when the main plate thickness was small or large.

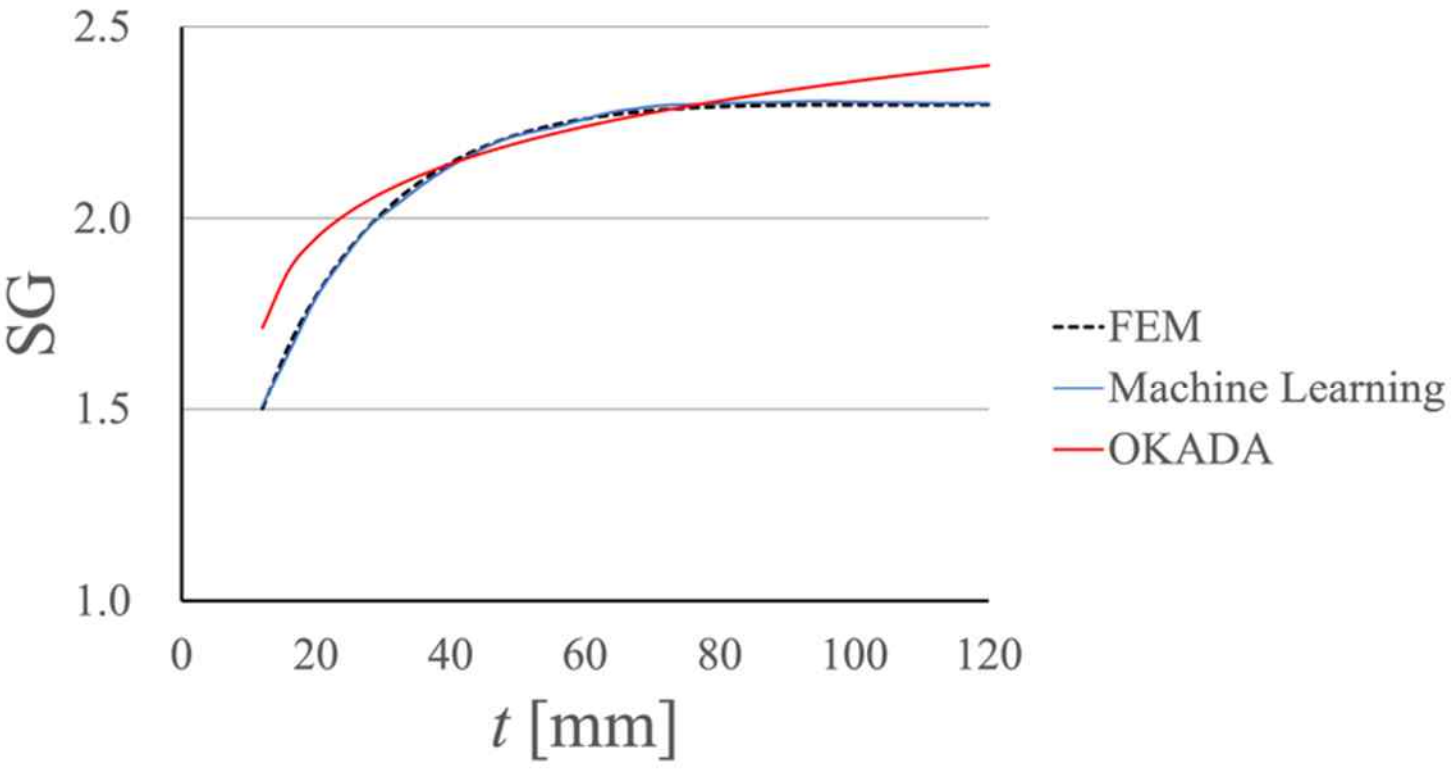

***Fig. 27*** *Comparison of SG by changing $t$ (axial force)*

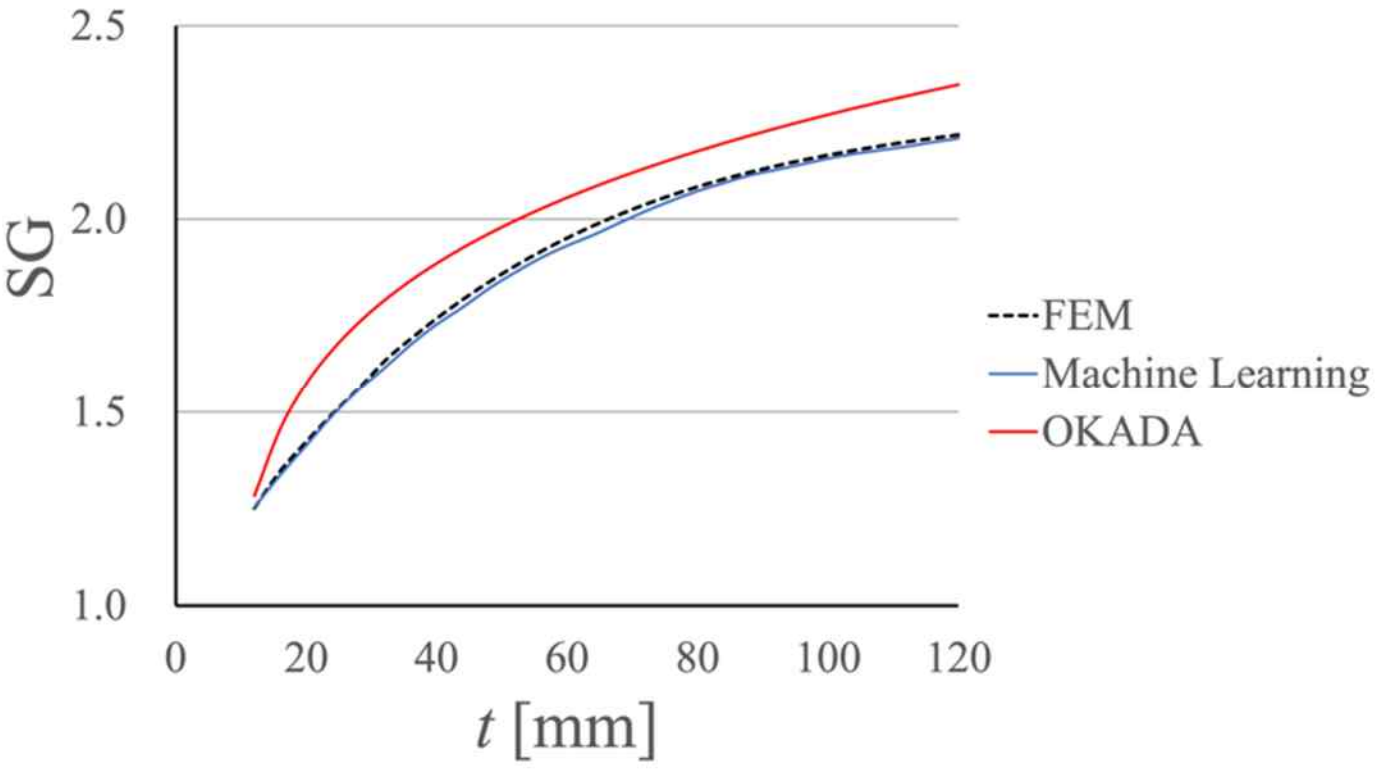

***Fig. 28*** *Comparison of SG by changing $t$ (bending)*

In all the cases, the results of machine learning were consistent with those of the FEM, demonstrating the excellent accuracy of the proposed method.

# 5. CONCLUSIONS

In this study, we developed an FEM surrogate model to estimate the SCF and SG of cruciform joints under axial and bending loads. The model was trained by machine learning using 100,000 randomly generated data points from five input parameters: main plate thickness, attached plate thickness, toe radius, weld leg length, and flank angle. Consequently, a remarkably improved accuracy was achieved compared with previous estimation formulae for a wider range of parameter combinations. This technology is expected to improve the quality control process of welded structures by enabling the determination of the fatigue strength distribution of welding once the weld geometries are measured.